\documentclass[aps,prb,reprint,floatfix,groupedaddress,amsmath,amssymb,
longbibliography]{revtex4-2}

\pdftrailerid{}
\usepackage[T1]{fontenc} 
\usepackage{mathtools}
\usepackage{graphicx}
\usepackage{lineno}
\usepackage{physics}
\usepackage{mathrsfs}
\usepackage{bm}
\usepackage{float}

\usepackage{xcolor}
\usepackage{hyperref}
\definecolor{RefBlue}{rgb}{0.07,0.23,0.47}
\hypersetup{pdfcreator={},colorlinks=true,linkcolor=RefBlue,citecolor=RefBlue,urlcolor=RefBlue}
\usepackage{placeins}
\usepackage{longtable}
\usepackage{multirow}
\usepackage{booktabs}
\usepackage{makecell}
\usepackage{dcolumn}
\usepackage[version=4]{mhchem}

\makeatletter
\newcommand{\warninput}[1]{\filename@parse{#1}\InputIfFileExists{#1}{}{\message{LaTeX Warning: File `\filename@base.\ifx\filename@ext\relax tex\else\filename@ext\fi' not found on input line \the\inputlineno}}}
\makeatother

\begin{document}
\title{A projector method for nonlinear harmonic generation in solids}
\author{YingXing Cheng}
\author{Congwei Xie}
\author{Zhihua Yang}
\email{zhyang@ms.xjb.ac.cn}
\author{Shilie Pan}
\email{slpan@ms.xjb.ac.cn}
\affiliation{Research Center for Crystal Materials; CAS Key Laboratory of Functional Materials and Devices for Special Environmental Conditions; Xinjiang Key Laboratory of Functional Crystal Materials; Xinjiang Technical Institute of Physics and Chemistry, Chinese Academy of Sciences, 40-1 South Beijing Road, Urumqi 830011, China.}
\affiliation{Center of Materials Science and Optoelectronics Engineering, University of Chinese Academy of Sciences, Beijing 100049, China.}
 \begin{abstract}
We derive a length-gauge expression for the harmonic polarization of an insulator in terms of the time-dependent projector onto the occupied states.
The method reduces the order of the density response needed for the $n$th harmonic from $n$ to $n-1$ for $n\geq2$.
Because the occupied projector is idempotent, the method avoids division by small or vanishing energy splittings when two occupied bands or two unoccupied bands approach or cross.
Second-harmonic generation (SHG) thus requires the first-order density response, while third-harmonic generation (THG) requires the response through second order.
For a model of monolayer hexagonal boron nitride (hBN), the root-mean-square deviations from the published SHG and THG conductivity magnitudes are $1.38\%$ and $2.34\%$ of the respective reference peaks.
For GaAs at a fundamental photon energy of $0.40$~eV, below the two-photon absorption threshold, we obtain $|\chi^{(2)}_{xyz}|=196.5$~pm/V, compared with approximately $213$~pm/V estimated from a published spectrum.
For longitudinal and mixed GaAs THG, the projector and the sum over Bloch bands differ by less than $0.12\%$ in complex spectral norm over five energies on the finest mesh tested.
For silicon, the projector and band-sum longitudinal THG spectra differ from the full third-order density-matrix result for the same Wannier Hamiltonian by $0.066\%$ and $0.068\%$, respectively, in relative complex spectral norm.
\end{abstract}
 \maketitle
\section{Introduction}\label{sec:introduction}

Optical harmonic generation extends the wavelength range of lasers and reveals symmetries of solids through the polarization of the emitted light.
Since the first observation of second-harmonic generation (SHG) \cite{franken1961}, phase-matched frequency doubling has provided access to the deep ultraviolet in $\mathrm{KBe_2BO_3F_2}$ \cite{chen2002kbbf} and, more recently, to wavelengths as short as $158.9\,\mathrm{nm}$ in the fluorooxoborate $\mathrm{NH_4B_4O_6F}$ (ABF) \cite{zhang2026abf}.
Because electric-dipole SHG requires broken inversion symmetry, it can probe interfacial structure in semiconductors and oxides and reveal the symmetry of twisted van der Waals interfaces \cite{lupke1993,rubano2013,yao2021twist}.
Magnetic order also changes the second-harmonic polarization, allowing SHG to image antiferromagnetic domains and distinguish spin configurations in layered magnets \cite{chauleau2017,sun2019cri3,sun2025crsbr}.
Third-harmonic generation (THG), which is allowed in centrosymmetric crystals, provides contrast in nonlinear microscopy \cite{barad1997} and a means of characterizing ultrashort pulses \cite{meshulach1997}.
Black phosphorus coupled to a plasmonic metasurface has recently been used for broadband frequency tripling in the mid-infrared \cite{zhu2025thg}.
Interpreting polarization-dependent harmonic intensities requires the relative phases of the susceptibility components that interfere in the emitted field \cite{kolthammer2005}.

Early calculations of semiconductor SHG used empirical pseudopotentials to relate the dispersion of the quadratic susceptibility in GaAs, InAs, and InSb to interband transitions \cite{fong1975}.
Subsequent independent-particle treatments expressed the susceptibility as sums over Bloch bands and made first-principles calculations of SHG spectra possible \cite{sipe1993,hughes1996,sipe2000}.
An apparent divergence at low frequency can occur in individual terms even in an insulator.
Sipe and Ghahramani used time-reversal symmetry to cancel such terms for SHG \cite{sipe1993}, and Chen \emph{et~al.} derived a regular expression for the second-order susceptibility that also applies to magnetic insulators \cite{chen2022magneto}.
A separate issue arises at a band degeneracy, where the individual eigenvectors depend on the basis chosen within the degenerate subspace.
In their Wannier interpolation, Chen \emph{et~al.} chose a basis within each degenerate subspace that simplified the derivatives of the Bloch states with respect to crystal momentum.
Their expression for the SHG susceptibility retains the Berry connections between degenerate states and is independent of this basis choice \cite{chen2022magneto}.

For THG, Moss \emph{et~al.} related the dispersion and anisotropy of semiconductor spectra to the underlying electronic bands \cite{moss1990}.
Aversa and Sipe obtained length-gauge expressions through third order by combining interband and intraband terms to eliminate spurious low-frequency poles \cite{aversa1995}.
In a sum-over-states calculation of bulk silicon THG using those expressions, Lan found poor convergence with respect to Brillouin-zone sampling below a photon energy of $0.5\,\mathrm{eV}$ and traced it to an intraband contribution containing small band splittings \cite{lan2016}.
At higher orders the corresponding susceptibilities are also of experimental interest.
Fifth-harmonic generation can probe the fifth-order susceptibility of cubic crystals \cite{nishizawa2020}, and harmonic yields in sapphire have been used to extract effective seventh-, ninth-, and eleventh-order susceptibilities in a regime with multiphoton intensity scaling \cite{han2019}.
For calculations at arbitrary order, the length-gauge density-matrix hierarchy uses covariant derivatives with respect to crystal momentum \cite{ventura2017}.
Velocity-gauge and diagrammatic expansions give alternative formulations \cite{passos2018,parker2019}.
Truncating band sums derived in a complete basis can break the equivalence of length and velocity gauges \cite{taghizadeh2017}.
Transforming the finite-band Hamiltonian itself into the velocity gauge preserves the equivalence for that model \cite{passos2018}.

An alternative to resolving every band separately is to describe the occupied states collectively.
The Berry phase of the occupied states determines changes in bulk polarization \cite{king1993} and can be followed during real-time propagation in an electric field \cite{souza2004}.
Attaccalite and Gr{\"u}ning used this approach to calculate the magnitudes and relative phase of the two independent THG components of bulk silicon \cite{attaccalite2013}.
Finite-field Floquet calculations also give access to harmonic spectra \cite{alliati2023}.
For SHG, the $2n+1$ theorem for the time-dependent density-functional action gives the quadratic susceptibility from first-order orbitals \cite{dalcorso1996}.
Related static methods treat homogeneous fields by Berry-phase perturbation theory \cite{nunes2001,veithen2005} and use density-matrix idempotency or spectral projection to obtain higher-order responses \cite{lazzeri2003,niklasson2004}.
More recently, projectors have been used to express shift current and polarization cumulants in terms of the geometry of band subspaces \cite{mitscherling2025,avdoshkin2025}, and quantum kinetic theory has identified geometric contributions to SHG and THG \cite{bhalla2022,sarkar2025}.
These observations motivate a computational question for gapped crystals with integer occupations.
To what order must one solve for the density matrix to obtain a given harmonic while avoiding inverses of energy splittings within either occupation subspace?

We consider an insulator described by a one-particle Hamiltonian and driven by a monochromatic electric field of frequency $\omega$.
Using the time-dependent projector onto the occupied states, we show that the polarization at $n\omega$ can be obtained from the density-matrix response through order $n-1$ in the field for $n\geq2$.
This formulation avoids division by energy splittings between two occupied bands or between two unoccupied bands.
SHG therefore requires only the first-order density response, and THG requires the response through second order.
Both formulas involve derivatives of the Hamiltonian with respect to crystal momentum through second order.

Section~\ref{sec:methods} derives the order reduction and gives the SHG and THG expressions, with the intermediate steps collected in Appendix~\ref{app:reduction}.
Section~\ref{sec:computational} describes the electronic-structure inputs, normalization, and reference calculations.
In Sec.~\ref{sec:results}, we test both harmonics against published spectra for the same two-band model of monolayer hexagonal boron nitride \cite{taghizadeh2017}.
For GaAs, we compare SHG with the calculation of Wang \emph{et al.} \cite{wang2017shg,wang2020erratum} and test longitudinal and mixed THG against the Aversa--Sipe sum-over-states expression evaluated over Bloch bands (the band sum).
For silicon, we compare the projector and band-sum THG spectra with the current obtained from the full third-order density matrix of the same Wannier Hamiltonian.
Section~\ref{sec:conclusions} summarizes the results.
 \section{Methods}\label{sec:methods}

\subsection{Length-gauge equation of motion}

We consider a gapped independent-electron system with field-free Hamiltonian $\hat H$ and integer occupations, and write the response for one spin component.
At crystal momentum $\mathbf k$, let $|u_{n\mathbf k}\rangle$ be the cell-periodic part of the Bloch eigenstate in band $n$, and let $v$ index the set $\mathrm{occ}$ of occupied bands.
The equilibrium density matrix is $\hat P(\mathbf k)=\sum_{v\in\mathrm{occ}}|u_{v\mathbf k}\rangle\langle u_{v\mathbf k}|$, and $\hat Q=1-\hat P$ projects onto the unoccupied subspace.
These projectors are well defined even at degeneracies within either subspace.
We suppress $\mathbf k$ where it is common to all factors.
A spatially uniform field $\mathbf E(t)=E_b(t)\mathbf e_b$ along the Cartesian unit vector $\mathbf e_b$ drives the density matrix $\hat\rho$ from its initial value $\hat P$.
In atomic units, with electron charge $q=-1$, its length-gauge equation of motion is \cite{aversa1995,ventura2017}
\begin{align}
 i\partial_t\hat\rho&=[\hat H_{\mathrm{tot}},\hat\rho],\notag\\
 \hat H_{\mathrm{tot}}&=\hat H-q\mathbf E(t)\cdot\hat{\mathbf r}.
\label{eq:td-liouville}
\end{align}
Here $\partial_t$ denotes differentiation with respect to time, $\hat H_{\rm tot}$ includes the field coupling, $\hat{\mathbf r}$ is the position operator, and brackets denote a commutator.

To take momentum derivatives, choose a locally smooth orthonormal basis $|e_{\alpha\mathbf k}\rangle=\sum_n|u_{n\mathbf k}\rangle U_{n\alpha}(\mathbf k)$ for the full band space retained in the calculation, where $U$ is unitary.
In a smooth eigenbasis $U$ can be the identity, while a Wannier basis generally mixes the eigenstates.
In this basis the Berry connection along $j$ has matrix elements $(\mathcal A_j)_{\alpha\beta}=i\langle e_{\alpha\mathbf k}|\partial_{k_j}e_{\beta\mathbf k}\rangle$, with $\partial_{k_j}=\partial/\partial k_j$.
Within the retained space, the position operator acts on the Bloch coefficients of a wave packet as $i\partial_{k_j}+\mathcal A_j$, as in Eq.~(2.4) of Ref.~\cite{blount1962}.
Consequently $[\hat r_j,\hat M]=iD_j\hat M$ for an operator diagonal in crystal momentum, where the covariant derivative has matrix $D_j M=\partial_{k_j}M-i[\mathcal A_j,M]$ and $M_{\alpha\beta}=\langle e_{\alpha\mathbf k}|\hat M|e_{\beta\mathbf k}\rangle$ \cite{aversa1995,ventura2017}.

Write the real field as $E_b(t)=\mathcal E_b e^{-izt}+\mathcal E_b^*e^{iz^*t}$, where $\mathcal E_b$ is the positive-frequency amplitude and $z=\omega+i\eta$ combines the fundamental angular frequency $\omega$ with the adiabatic switch-on rate $\eta>0$.
At order $n$, the positive $n$th harmonic selects $n$ positive-frequency factors.
Let $\hat\rho_n$ denote the coefficient of $\lambda^n$ in the density at this harmonic, with $\lambda=q\mathcal E_b e^{-izt}$ and $\hat\rho_0=\hat P$.
With the Liouvillian defined by $\mathcal L\hat M=[\hat H,\hat M]$, Eq.~\eqref{eq:td-liouville} gives the length-gauge recursion \cite{ventura2017}
\begin{align}
 (\mathcal L-nz)\hat\rho_n&=iD_b\hat\rho_{n-1},
 \qquad \hat\rho_0=\hat P .
 \label{eq:liouville}
\end{align}
The frequency argument of $\hat\rho_n$ is $nz=n\omega+in\eta$ because all $n$ factors of the driving field have the same adiabatic switch-on.
Unitary evolution in the real field preserves $\hat\rho^2=\hat\rho$, so the harmonic coefficients satisfy idempotency order by order.

\subsection{Recursion for the occupied projector}
\label{subsec:arbitrary-recursion}

At order $m\geq1$, idempotency gives $\hat P\hat\rho_m+\hat\rho_m\hat P+\hat C_m=\hat\rho_m$, where $\hat C_m$ collects the products of lower-order densities,
\begin{align}
 \hat C_m&=\sum_{j=1}^{m-1}\hat\rho_j\hat\rho_{m-j},
 \qquad \hat C_1=0 .
 \label{eq:arbitrary-products}
\end{align}
As in static density-matrix perturbation theory \cite{lazzeri2003,niklasson2004}, projecting this identity on both sides with $\hat P$ or $\hat Q$ fixes the two diagonal blocks,
\begin{align}
 \hat P\hat\rho_m\hat P&=-\hat P\hat C_m\hat P,\qquad
 \hat Q\hat\rho_m\hat Q=\hat Q\hat C_m\hat Q .
 \label{eq:arbitrary-blocks}
\end{align}
Each diagonal block contains all matrix elements within its subspace, including those between distinct bands.
For any $\hat M$, let $\mathcal D(\hat M)=\hat P\hat M\hat P+\hat Q\hat M\hat Q$ select these same-occupation blocks and $\mathcal O(\hat M)=\hat P\hat M\hat Q+\hat Q\hat M\hat P$ select the cross-occupation blocks.
Because $[\hat H,\hat P]=0$, $\mathcal L$ preserves each block.
For complex frequency $w$, the inverse of the shifted Liouvillian is its resolvent \cite{rocca2008}.
We use the sign convention $\mathcal R(w)\hat M=(\mathcal L-w)^{-1}\mathcal O(\hat M)$ and call $\mathcal R(w)$ the restricted resolvent because the inverse acts only on the two cross-occupation blocks.
Combining their solution from Eq.~\eqref{eq:liouville} with Eq.~\eqref{eq:arbitrary-blocks} gives
\begin{align}
 \hat\rho_m&=i\mathcal R(mz)D_b\hat\rho_{m-1}
                +\hat Q\hat C_m\hat Q-\hat P\hat C_m\hat P .
 \label{eq:arbitrary-recursion}
\end{align}
In the eigenbasis of $\hat H$, with band energies $\varepsilon_m$ at the same $\mathbf k$, the restricted inverse divides each cross-occupation element $M_{ml}$ by $\varepsilon_m-\varepsilon_l-w$.
It retains the interband resonances at finite frequency and is finite at $w=0$ for a gapped system.
At each crystal momentum, the recursion can be evaluated with matrix products and elementwise division on these two blocks, which avoids explicit sums over sequences of intermediate bands.

For a field along direction $j$, denote the first-order density matrix at complex frequency $w$ by $\hat Y_j(w)=i\mathcal R(w)D_j\hat P$.
Let $\hat Y=\hat Y_b(z)=\hat\rho_1$ and $\hat X=\hat\rho_2$.
The first two orders of Eq.~\eqref{eq:arbitrary-blocks} give
\begin{align}
 \hat P\hat Y\hat P&=\hat Q\hat Y\hat Q=0,\notag\\
 \hat P\hat X\hat P&=-\hat P\hat Y^2\hat P,\qquad
 \hat Q\hat X\hat Q=\hat Q\hat Y^2\hat Q .
\label{eq:projector-blocks}
\end{align}
The off-diagonal part of $\hat X$ is $\mathcal O(\hat X)=i\mathcal R(2z)D_b\hat Y$.

\subsection{Polarization at arbitrary harmonic order}
\label{subsec:projector-derivation}

Let $a$ be the measured Cartesian direction and $b$ the direction of the applied field.
At fixed observation time $t$, compare evolutions from the same equilibrium projector $\hat P$ with the entire real field scaled by $h\in[0,1]$.
The density matrix $\hat\rho(h)$ projects onto the subspace spanned by the initially occupied orbitals after propagation to $t$ in the scaled field.
Let $q p_a(h)$ be their electronic dipole along $a$ per primitive cell for one spin component, evaluated from the occupied-state Berry phase on the branch continuous from $h=0$ \cite{king1993,souza2004}.
The induced displacement is $p_a(1)-p_a(0)$.
Differentiating the occupied-state Berry phase along this path gives the mixed curvature in $(h,k_a)$, which we write in projector form \cite{souza2004,mitscherling2025},
\begin{align}
 \frac{dp_a}{dh}
 &=i\left\langle\operatorname{Tr}\left(
   \hat\rho[\partial_h\hat\rho,D_a\hat\rho]
 \right)\right\rangle_{\mathrm{BZ}} .
 \label{eq:position-berry}
\end{align}
Here all factors refer to the same $(\mathbf k,t;h)$, $\operatorname{Tr}$ is the matrix trace at fixed $\mathbf k$, and $\langle\cdot\rangle_{\rm BZ}$ denotes the integral over the Brillouin zone divided by its volume.
This use of the time-dependent electronic polarization is also the starting point of dynamical Berry-phase calculations of harmonic generation \cite{attaccalite2013}.

The order-$n$ contribution to $p_a(h)-p_a(0)$ at the positive $n$th harmonic is $K_n(h\lambda)^n$.
The corresponding dipole coefficient per cell for one spin component is $S^{(n)}_{ab\ldots b}=q^{n+1}K_n$, since each field interaction supplies one charge and the conversion from position to dipole supplies one more.
Summing $S^{(n)}_{ab\ldots b}\mathcal E_b^n$ over spin and dividing by the primitive-cell volume gives the bulk polarization amplitude $\mathcal P_{a,n}$ and hence the current amplitude $j_{a,n}=-inz\mathcal P_{a,n}$.
Section~\ref{subsec:harmonic-extraction} gives the corresponding sheet normalization and the conversion to susceptibility.

Differentiating $(h\lambda)^n$ in Eq.~\eqref{eq:position-berry} selects $nK_n$ as the coefficient of $h^{n-1}\lambda^n$.
Let $r,s,t$ be the orders drawn from $\hat\rho$, $\partial_h\hat\rho$, and $D_a\hat\rho$, respectively, so $r+s+t=n$ and differentiation of $(h\lambda)^s$ supplies the weight $s$.
Only the term with $s=n$ involves $\hat\rho_n$, and its contribution to $K_n$ is $-i\langle\operatorname{Tr}([\hat P,D_a\hat P]\hat\rho_n)\rangle_{\rm BZ}$.
The commutator has only cross-occupation blocks, so the final resolvent in Eq.~\eqref{eq:arbitrary-recursion} can act on it inside the trace.
Integrating by parts over the Brillouin zone then gives
\begin{align}
 K_n={}&-i\left\langle\operatorname{Tr}\bigl(
 D_b[\hat P,\hat Y_a(-nz)]\hat\rho_{n-1}\bigr)
 \right\rangle_{\mathrm{BZ}}\notag\\
 &+\frac{i}{n}
 \sum_{\substack{r+s+t=n\\r,t\geq0,\ 1\leq s<n}}
 s\left\langle\operatorname{Tr}\bigl(
 \hat\rho_r[\hat\rho_s,D_a\hat\rho_t]\bigr)
 \right\rangle_{\mathrm{BZ}} .
\label{eq:arbitrary-reduced}
\end{align}
For $n\geq2$, Eq.~\eqref{eq:arbitrary-reduced} requires density responses only through order $n-1$, including the first-order response $\hat Y_a(-nz)$ for the output direction.
The sign of its argument follows from the transpose of the resolvent in a bilinear trace.
The physical harmonic is at $nz$.
Appendix~\ref{app:reduction} gives the derivation.
In the limit $z\to0$, Eq.~\eqref{eq:arbitrary-reduced} gives the static polarization coefficient of a gapped insulator.

At linear order it is simplest to use Eq.~\eqref{eq:position-berry} directly.
It gives $K_1=-i\langle\operatorname{Tr} ([\hat P,D_a\hat P]\hat Y_b(z))\rangle_{\mathrm{BZ}}$.
This is the usual interband polarization from the first-order density response \cite{aversa1995,ventura2017}.

\subsection{Second- and third-harmonic generation}

We obtain the SHG and THG coefficients by setting $n=2$ and $n=3$ in Eq.~\eqref{eq:arbitrary-reduced}, with $\hat\rho_1=\hat Y$ and $\hat\rho_2=\hat X$.
For $n=2$, only the $(r,s,t)=(0,1,1)$ term survives in the sum.
Integrating the first trace by parts in $k_b$ and using $S^{(2)}_{abb}=q^3K_2$ with $q=-1$ gives
\begin{align}
 S_{abb}^{(2)}=-i\big\langle\operatorname{Tr}\big(
 &[\hat P,\hat Y_a(-2z)]D_b\hat Y\notag\\
 &+\tfrac12[\hat P,\hat Y]D_a\hat Y
 \big)\big\rangle_{\mathrm{BZ}} .
\label{eq:projector-shg}
\end{align}
For $n=3$, the first trace in Eq.~\eqref{eq:arbitrary-reduced} already contains $\hat X$, and only the $(0,1,2)$ term in the sum differentiates it.
After integration by parts in $k_a$ and cyclic permutation within the trace, the terms multiplying $\hat X$ combine into $\hat B_{ab}$.
With $q^4=1$ the dipole coefficient is
\begin{align}
 S_{abbb}^{(3)}
 &=-i\left\langle\operatorname{Tr}
       (\hat B_{ab}\hat X)\right\rangle_{\mathrm{BZ}},\notag\\
 \hat B_{ab}
 &=D_b[\hat P,\hat Y_a(-3z)]+[\hat P,D_a\hat Y] .
\label{eq:projector-thg}
\end{align}
Thus SHG requires only first-order density responses.
THG also requires $\hat X$, including both diagonal blocks in Eq.~\eqref{eq:projector-blocks}.
They contribute through $[D_b\hat P,\hat Y_a(-3z)]$ in $\hat B_{ab}$.
The formulas above apply to a field polarized along $b$.
For different input directions at the same frequency, we expand in the field components and symmetrize over the input indices.

\subsection{Hamiltonian and polarization matrix elements}

The SHG and THG expressions, Eqs.~\eqref{eq:projector-shg} and \eqref{eq:projector-thg}, both contain a momentum derivative of the first-order response $\hat Y_j(w)$.
SHG contains this derivative explicitly, and for THG it enters both the operator $\hat B_{ab}$ and the off-diagonal blocks of $\hat X$.
Let $\hat H_0$ denote the unshifted Hamiltonian and $s$ a rigid energy shift of the unoccupied states, so the field-free Hamiltonian used in the response is $\hat H=\hat H_0+s\hat Q$ \cite{hughes1996,cheng2026scissors}.
Applying $D_j$ to $[\hat H_0,\hat P]=0$ determines the cross-occupation blocks of $D_j\hat P$ from the unshifted velocity $\hat v_j^0=D_j\hat H_0$.
Applying $D_i$ once more introduces $[D_iD_j\hat H_0,\hat P]$ in the equation for $D_iD_j\hat P$.
The corresponding derivatives of $\hat P^2=\hat P$ fix the blocks within each subspace.
The shifted velocity is $D_i\hat H=\hat v_i^0-sD_i\hat P$.
In a plane-wave basis the velocity includes the momentum derivative of the nonlocal pseudopotential as well as the kinetic contribution \cite{ismailbeigi2001}.
In a Wannier basis we evaluate the momentum derivatives from the Fourier representations of the Hamiltonian and position matrices \cite{marzari2012,ibanez2018}.
The symmetrized Hessian for mixed directions is $(D_iD_j\hat H_0+D_jD_i\hat H_0)/2$.
For the mixed GaAs THG comparison we retain the ordered derivatives $D_iD_j\hat H_0$ before averaging over the input permutations.

Applying $D_i$ to the first-order equation $(\mathcal L-w)\hat Y_j(w)=iD_j\hat P$ gives
\begin{align}
 (\mathcal L-w)D_i\hat Y_j(w)&=iD_iD_j\hat P-[D_i\hat H,\hat Y_j(w)] .
 \label{eq:deriv-rho1}
\end{align}
Applying $\mathcal R(w)$ to the right-hand side gives the off-diagonal blocks of $D_i\hat Y_j(w)$.
Its diagonal blocks follow by applying $D_i$ to $\hat P\hat Y_j(w)\hat P=\hat Q\hat Y_j(w)\hat Q=0$.
Thus the momentum derivative of the first-order response introduces the Hamiltonian Hessian in both harmonics, even though SHG requires only the first-order density response.

The longitudinal linear response uses only first momentum derivatives of the Hamiltonian.
For longitudinal harmonics of order $n\geq3$, Hamiltonian derivatives through order $n-1$ suffice (Appendix~\ref{app:reduction}).

For $i=j=b$ and $w=z$, $iD_b\hat Y$ is the source in the second-order equation $(\mathcal L-2z)\hat X=iD_b\hat Y$.
To obtain its same-occupation blocks, differentiate $\hat P\hat Y+\hat Y\hat P=\hat Y$ with respect to $k_b$ using $D_b$ and substitute $iD_b\hat P=(\mathcal L-z)\hat Y$.
Since $[\hat H,\hat P]=0$, the projection $\mathcal D$ of Sec.~\ref{subsec:arbitrary-recursion} gives
\begin{align}
 \mathcal D(iD_b\hat Y)
 &=(\mathcal L-2z)(\hat Q\hat Y^2\hat Q-\hat P\hat Y^2\hat P).
 \label{eq:population-cancel}
\end{align}
For two states of the same occupation, the source thus contains the factor $\varepsilon_m-\varepsilon_l-2z$, and Eq.~\eqref{eq:projector-blocks} fixes the corresponding entry of $\hat X$ from $\hat Y^2$ even if this factor vanishes as $\eta\to0^+$.
Only the blocks connecting opposite occupations require the restricted inverse $\mathcal R(2z)$.

\subsection{Full-current method for longitudinal harmonic generation}
\label{subsec:full-current}

The full-current method gives the longitudinal current at order $n$ by taking the trace of the velocity along the field with the order-$n$ density response $\hat\rho_n$.
The length-gauge recursion in Eq.~\eqref{eq:liouville} gives this response \cite{ventura2017}, as in density-matrix calculations of SHG \cite{bhalla2022} and THG \cite{sarkar2025}.
For the insulating systems considered here, we implement the recursion using the occupied and unoccupied blocks of Sec.~\ref{subsec:arbitrary-recursion}.
SHG uses the full $\hat\rho_2$ from Eqs.~\eqref{eq:arbitrary-recursion} and~\eqref{eq:projector-blocks}.
For THG, applying Eq.~\eqref{eq:arbitrary-recursion} once more gives
\begin{align}
 \hat\rho_3&=i\mathcal R(3z)D_b\hat\rho_2
       +\mathcal B(\{\hat\rho_1,\hat\rho_2\}) ,
 \label{eq:reference-intrablock}
\end{align}
where $\mathcal B(\hat M)=\hat Q\hat M\hat Q-\hat P\hat M\hat P$ and $\{\hat A,\hat B\}=\hat A\hat B+\hat B\hat A$.
The first term supplies the two cross-occupation blocks, and the second supplies both same-occupation blocks by idempotency \cite{lazzeri2003}.

To evaluate the source $iD_b\hat\rho_2$ analytically, write $D=D_b$, $\hat P_j=D^j\hat P$, $\hat v=D\hat H$, and $\hat W=D^2\hat H$.
For bands $m,l$ with different equilibrium occupations $f_m,f_l$, differentiation of $[\hat H_0,\hat P]=0$ gives $(\hat P_1)_{ml}=(f_m-f_l)(D\hat H_0)_{ml}/(\varepsilon_m^0-\varepsilon_l^0)$, where $\varepsilon_m^0$ is an unshifted eigenvalue.
Successive derivatives of this commutator and of $\hat P^2=\hat P$ give $\hat P_2$ and $\hat P_3$.
For SHG, Eq.~\eqref{eq:deriv-rho1} with $i=j=b$ and $w=z$ determines the cross-occupation blocks of $D\hat\rho_1$.
For THG, differentiating the first-order equation twice and the second-order equation once with respect to $k_b$ gives
\begin{align}
 (\mathcal L-z)D^2\hat\rho_1
    &=i\hat P_3-[\hat W,\hat\rho_1]
      -2[\hat v,D\hat\rho_1],\notag\\
 (\mathcal L-2z)D\hat\rho_2
    &=iD^2\hat\rho_1-[\hat v,\hat\rho_2].
\label{eq:reference-derivatives}
\end{align}
We first apply $\mathcal R(z)$ to the first source for the cross-occupation blocks of $D^2\hat\rho_1$, then use the complete $D^2\hat\rho_1$ in the second source and apply $\mathcal R(2z)$ for the cross-occupation blocks of $D\hat\rho_2$.
At each step, differentiating idempotency supplies the blocks within the occupied and unoccupied subspaces,
\begin{align}
 \mathcal D(D\hat\rho_1)
    &=\mathcal B(\{\hat P_1,\hat\rho_1\}),\notag\\
 \mathcal D(D^2\hat\rho_1)
    &=\mathcal B\bigl(\{\hat P_2,\hat\rho_1\}
                    +2\{\hat P_1,D\hat\rho_1\}\bigr),\notag\\
 \mathcal D(D\hat\rho_2)
    &=\mathcal B\bigl(\{\hat P_1,\hat\rho_2\}
                    +\{\hat\rho_1,D\hat\rho_1\}\bigr).
\label{eq:reference-derivative-blocks}
\end{align}
Combining the four blocks of $D_b\hat\rho_2$ completes the source for Eq.~\eqref{eq:reference-intrablock}.
Section~\ref{subsec:reference-calculations} gives the current and polarization used in the longitudinal comparisons.

\subsection{Relation to other formulations}\label{sec:discussion}

The harmonic recursion in Eq.~\eqref{eq:liouville} follows the covariant length-gauge construction of Ventura \emph{et al.} \cite{ventura2017}.
The use of projectors is also closely related to the geometric formulation of Mitscherling, Avdoshkin, and Moore \cite{mitscherling2025,avdoshkin2025}.
In that work, spectral projectors onto individual bands or degenerate groups describe the second-order dc photocurrent, while the total occupied projector enters the polarization cumulants.
In Eq.~\eqref{eq:arbitrary-reduced} the time-dependent occupied projector determines the polarization at each harmonic.
At zero frequency its block relations reduce to those of static density-matrix perturbation theory \cite{lazzeri2003,niklasson2004}.
The action-based calculation of Dal Corso, Mauri, and Rubio also obtains SHG from the first-order response \cite{dalcorso1996}.
Their treatment includes self-consistent local fields.
Equation~\eqref{eq:projector-shg} applies to a fixed one-electron Hamiltonian.

Sarkar, Mandal, and Agarwal express the third-order density response in the energy eigenbasis and include phenomenological relaxation \cite{sarkar2025}.
Here the factor $n\eta$ at harmonic order $n$ comes entirely from switching on the driving field in the unitary equation of motion.
In a gapped system with integer occupations, the momentum derivative and the interband connection terms in the band representation together form the covariant derivative in Eq.~\eqref{eq:liouville}.
In our projector construction, idempotency supplies the same-occupation blocks of the second-order density [Eq.~\eqref{eq:projector-blocks}], and the auxiliary response $\hat Y_a(-3z)$ retains the three-photon resonance in Eq.~\eqref{eq:projector-thg} without constructing the third-order density.
For longitudinal harmonics, the projector polarization and the polarization obtained from the full density-matrix current agree after integration over the Brillouin zone for the same Hamiltonian, field convention, and complex frequency $nz$ at harmonic order $n$.
The integrations by parts in Appendix~\ref{app:reduction} use the periodicity of the integrands, and a finite $k$-point mesh can leave a residual in the sum of a total momentum derivative.
  \section{Computational details}
\label{sec:computational}

\subsection{Monolayer hBN model}

For monolayer hBN we use the empirical pseudopotential Hamiltonian and parameters of Taghizadeh \emph{et al.} \cite{taghizadeh2017}.
We diagonalize the Hamiltonian in their 43-plane-wave basis and retain the lowest two bands for the optical response, with one occupied band per spin.
We use a broadening of $\hbar\eta=30$ meV per input.
Section~S1 of the Supplemental Material~\cite{supplemental} gives the Hamiltonian parameters and the projected current operator.

\subsection{Bulk electronic-structure inputs}

We calculate the electronic structure of bulk GaAs and silicon with Quantum ESPRESSO (QE) 7.5 \cite{qe2009} and construct the Wannier Hamiltonian and position matrices with Wannier90 3.1.0 \cite{wannier902020}.
For both materials we select a smooth Bloch subspace by disentanglement and minimize the quadratic spread of the Wannier functions within that subspace \cite{souza2001dis,marzari1997wf}.
We neglect spin--orbit coupling and use a fundamental broadening of $\hbar\eta=50$ meV for the two Wannier models.

\paragraph{GaAs SHG and THG.}
For zinc-blende GaAs ($a=5.652$~\AA), we use the Perdew--Burke--Ernzerhof (PBE) functional \cite{pbe1996} and scalar-relativistic norm-conserving PseudoDojo pseudopotentials \cite{pseudodojo2018}.
The plane-wave cutoffs are $82$ Ry for the wave functions and $328$ Ry for the charge density.
We use a $\Gamma$-centered $8\times8\times8$ $k$-point mesh for the self-consistent calculation and compute 34 bands on a $6\times6\times6$ mesh for Wannier interpolation.
We exclude the ten lowest semicore bands and initialize the 18 Wannier functions with $s$, $p$, and $d$ trial orbitals on Ga and As.
Four bands per spin are occupied in the resulting model.
The upper edge of the frozen window is $7.18$ eV above the valence-band maximum.
A $0.896$ eV scissor shift raises the direct gap at $\Gamma$ from $0.524$ to $1.42$ eV \cite{wang2017shg}.

\paragraph{Silicon THG.}
For silicon ($a=5.43$~\AA), we use the local-density approximation (LDA) \cite{perdew1981} and a norm-conserving pseudopotential \cite{siliconvbc}.
The self-consistent calculation uses an $8\times8\times8$ $k$-point mesh shifted by half a mesh spacing along each reciprocal-lattice direction.
A $\Gamma$-centered $20\times20\times20$ mesh with 15 bands supplies the 14-orbital Wannier model.
We initialize the Wannier functions using selected columns of the density matrix \cite{damle2018}, with a complementary-error-function weight centered at $22.0$ eV and width parameter $2.5$ eV.
The upper edge of the frozen window is $4.00$ eV above the valence-band maximum.
We apply a $0.69$ eV scissor shift and evaluate the silicon THG spectrum on a half-shifted $96\times96\times96$ $k$-point mesh, repeating selected frequencies on a half-shifted $80\times80\times80$ mesh and a $\Gamma$-centered $96\times96\times96$ mesh.
At a fundamental photon energy of $2.00$ eV we also evaluate the projector and full third-order density-matrix responses on a $\Gamma$-centered $80\times80\times80$ mesh and on centered and half-shifted $128\times128\times128$ and $192\times192\times192$ meshes, with the same Hamiltonian and broadening.

\subsection{Response normalization}
\label{subsec:harmonic-extraction}

For an input Fourier amplitude $\mathcal E_b$ at complex frequency $z=\omega+i\eta$, the positive-frequency polarization amplitude in SI units is
\begin{align}
 \mathcal P_{a,n}&=\epsilon_0
 \chi^{(n)}_{ab\ldots b}(-nz;z,\ldots,z)
 \mathcal E_b^n .
 \label{eq:thg-convention}
\end{align}
The Brillouin-zone average is spin weighted and divided by the primitive-cell volume for bulk crystals or by the primitive-cell area for a monolayer.
The spin degeneracy contributes a factor of two in all three materials.
We report bulk SHG in pm/V and the Cartesian bulk THG spectra in $10^{-10}$ esu.
For a cosine field with peak amplitude $E_0$, the positive-frequency amplitude is $\mathcal E_b=E_0/2$, and the complex third-harmonic amplitude in the same peak-field convention is $2\mathcal P_{a,3}$.
For the Cartesian GaAs and silicon THG spectra we therefore use $2\times(1/2)^3=1/4$ times the susceptibility defined by Eq.~\eqref{eq:thg-convention}, following Lan's peak-field convention \cite{lan2016}.

For monolayer hBN we obtain the sheet current from the polarization as $j_n=-inz\mathcal P_n$.
Taghizadeh \emph{et al.} \cite{taghizadeh2017} use the field variable $E(\omega)=2\mathcal E_b$, so the SHG and THG sheet conductivities in their convention are the coefficients of $\mathcal E_b^2$ and $\mathcal E_b^3$ in the current divided by four and eight, respectively.
We express the SHG and THG sheet conductivities in units of $\sigma_2$ and $\sigma_3$, respectively, where
\begin{align}
 \sigma_2&=\frac{e^3a}{8\gamma_0\hbar},\qquad
 \sigma_3=\frac{e^4a^2}{16\gamma_0^2\hbar}.
 \label{eq:hbn-conductivity-units}
\end{align}
The B--N bond length is $a_0=1.45$~\AA, giving an in-plane lattice constant $a=\sqrt{3}\,a_0\simeq2.51$~\AA.
With $e$ the elementary charge and $\gamma_0=2.33$ eV, these scales are $\sigma_2\simeq3.28\times10^{-15}$ S m/V and $\sigma_3\simeq1.77\times10^{-25}$ S m$^2$/V$^2$.
\space 

\subsection{Reference calculations}
\label{subsec:reference-calculations}

The projector formulas for SHG and THG are Eqs.~\eqref{eq:projector-shg} and~\eqref{eq:projector-thg}.
For comparisons on a common electronic structure we use the same band energies, optical matrix elements, and complex input frequency in the projector and band-sum calculations.
For the Wannier calculations we use the interpolation and optical matrix elements of NLOkit \cite{cheng2026scissors}.

\paragraph{Band sum.}
Aversa and Sipe express the third-order response as the sum of an interband polarization and a contribution from the intraband current \cite{aversa1995}.
Let $\chi_\chi^{abcd}$ be the ordered susceptibility of the interband polarization and $\sigma_{\rm intra}^{abcd}$ the ordered conductivity of the intraband current.
For the time dependence $e^{-3izt}$, the THG susceptibility in SI units is
\begin{align}
 \chi^{(3)}_{abcd}(-3z;z,z,z)
 &=\mathcal S_{bcd}\!\left[
     \chi_\chi^{abcd}+\frac{\sigma_{\rm intra}^{abcd}}{-3iz\epsilon_0}
   \right].
 \label{eq:as-thg-total}
\end{align}
Here $\mathcal S_{bcd}$ averages over all six permutations of the input indices with the output index $a$ fixed.
The interband polarization sums the dipole matrix elements weighted by the third-order interband coherences.
The intraband current includes the band velocities weighted by the third-order populations and a field-dependent term involving the second-order density matrix.
We evaluate the interband polarization and intraband current as sums over Bloch bands using Eqs.~(35) and (38) of Aversa and Sipe \cite{aversa1995}, respectively.
For the terms with coincident indices in the interband sum over four band indices, we use the form given in Eq.~(8) of Lan \cite{lan2016}.
Section~S2 of the Supplemental Material~\cite{supplemental} gives the implemented forms of the two rearranged band sums and the energy-cutoff prescription.

\paragraph{Longitudinal harmonic response from the full current.}
For the full-current comparisons in GaAs and silicon, we use the analytic derivatives of Sec.~\ref{subsec:full-current}.
For THG we construct $\hat\rho_3$ from Eq.~\eqref{eq:reference-intrablock} and evaluate the charge current along the field direction $b$.
The same trace gives the GaAs SHG current with $\hat\rho_2$ for the field and readout along $[111]$.
For $n=2,3$ the current and polarization amplitudes are
\begin{align}
 \mathcal J_{b,n}^{\rm full}
 &=\frac{g_s(q\mathcal E_b)^n}{V_{\rm cell}}
   \sum_{\mathbf k}w_{\mathbf k}
   \operatorname{Tr}\!\left[(qD_b\hat H)\hat\rho_n\right],\notag\\
 \mathcal P_{b,n}^{\rm full}&=\frac{\mathcal J_{b,n}^{\rm full}}{-inz}.
 \label{eq:full-thg-current}
\end{align}
Here $w_{\mathbf k}$ are normalized Brillouin-zone weights, $g_s$ is the spin degeneracy, and $V_{\rm cell}$ is the primitive-cell volume.
Equation~\eqref{eq:thg-convention} converts the polarization to the susceptibility.
 \section{Results}\label{sec:results}

We compare the harmonic conductivities of monolayer hBN with published spectra for the same Hamiltonian.
For bulk GaAs and silicon we compare the projector, band sum, and full density-matrix calculations using the same electronic structure within each comparison.

\subsection{Harmonic conductivities of monolayer hBN}
\label{subsec:hbn-model}

\begin{figure}[tb]
\centering
\includegraphics[width=\columnwidth]{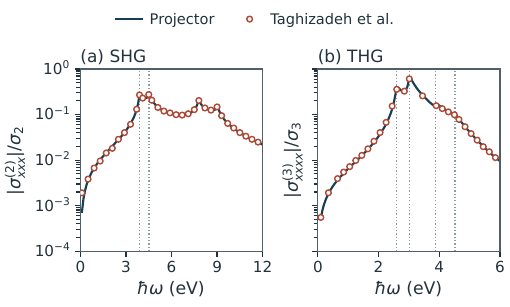}
\caption{\label{fig:hbn-model}Published hBN finite-basis model.
(a) SHG and (b) THG sheet-conductivity magnitudes.
Solid curves give the projector result on a $768\times768\times1$ $k$-point mesh.
Open circles show values from the two-band length-gauge curves (method A) in Figs.~4 and 6(b) of Ref.~\cite{taghizadeh2017}.
Both panels use logarithmic vertical scales and $30$ meV fundamental broadening.
The ordinates are $|\sigma^{(2)}_{xxx}|/\sigma_2$ in (a) and $|\sigma^{(3)}_{xxxx}|/\sigma_3$ in (b), with $\sigma_2$ and $\sigma_3$ defined in Eq.~\eqref{eq:hbn-conductivity-units}.
The guides mark fractions of the direct gap $E_g$ and the transition energy $E_{\rm vH}$ at the van Hove singularity.
They lie at $E_g/2$ and $E_{\rm vH}/2$ in (a), and $E_g/3$, $E_{\rm vH}/3$, $E_g/2$, and $E_{\rm vH}/2$ in (b).}
\end{figure}

The direct transition energies at $K$ and $M$ are $7.78$ and $9.04$ eV, respectively, in agreement with Ref.~\cite{taghizadeh2017}.
Figure~\ref{fig:hbn-model} compares our $|\sigma^{(2)}_{xxx}|$ and $|\sigma^{(3)}_{xxxx}|$ with the two-band length-gauge spectra of Taghizadeh \emph{et al.}, who evaluated the generalized derivatives directly \cite{taghizadeh2017}.
On a $768\times768\times1$ $k$-point mesh, the root-mean-square differences from the reference magnitudes, normalized to the peak reference value at each order, are $1.38\%$ for SHG and $2.34\%$ for THG.
Refining the mesh from $384\times384\times1$ to $768\times768\times1$ changes the calculated magnitude spectra by $0.045\%$ and $0.50\%$ in relative $L^2$ norm, respectively.
On a common $48\times48\times1$ mesh, the band sum also reproduces the complex projector THG conductivity to within $2\times10^{-11}$ in pointwise relative difference.

\subsection{Direct and Wannier-interpolated band structures}
\begin{figure}[tb]
\centering
\includegraphics{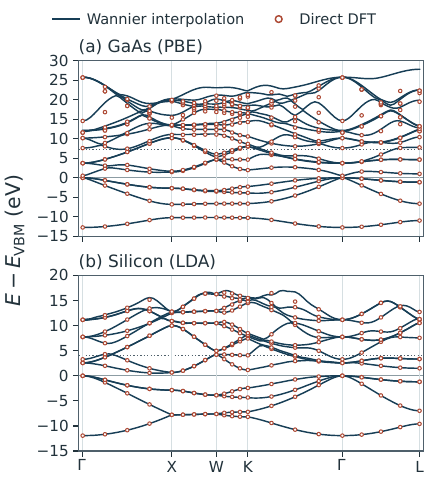}
\caption{\label{fig:qe-wannier-bands}Direct and Wannier-interpolated Kohn--Sham bands for (a) GaAs (PBE) and (b) silicon (LDA) at 121 $k$ points along the same high-symmetry path in the face-centered-cubic Brillouin zone.
The panels span the full energy range of the 18 GaAs and 14 silicon bands included in the comparison.
Solid lines give the Wannier bands.
Open circles show directly calculated eigenvalues at every sixth $k$ point along the path and at each labeled symmetry point.
In each panel the valence-band maximum on the corresponding QE training mesh sets the energy zero.
The dotted horizontal lines mark the upper edges of the frozen windows.}
\end{figure}

Figure~\ref{fig:qe-wannier-bands} compares the Wannier-interpolated bands with Kohn--Sham eigenvalues calculated directly along the same path, using PBE for GaAs and LDA for silicon.
To test interpolation between mesh points, we select the path points omitted from the mesh used to construct each Wannier model (112 points for GaAs and 113 for silicon).
At each of these points we pair the direct and interpolated eigenvalues in order of increasing energy.
Within the frozen energy window, the root-mean-square difference is $13.3$ meV for GaAs and $6.57$ meV for silicon.
Above the frozen windows the interpolated bands can deviate substantially from the directly calculated bands, particularly in GaAs.
The silicon indirect gap sampled along this path is $0.527$ eV from the direct LDA calculation and $0.524$ eV from Wannier interpolation.

\subsection{Second- and third-harmonic generation in GaAs}

\begin{figure}[tb]
\centering
\includegraphics{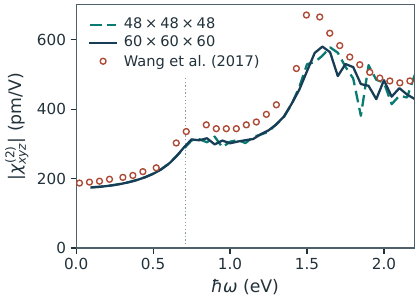}
\caption{Magnitude of the GaAs SHG susceptibility.
Lines are projector calculations from the Wannier-interpolated PBE Hamiltonian on two $k$-point meshes, using a $0.896$ eV scissor and $50$ meV fundamental broadening.
Open symbols show the scissor-corrected PBE result from Fig.~4(a) of Wang et al. \cite{wang2017shg}.
The dotted line marks half the target gap, $0.71$ eV.}
\label{fig:gaas-wang}
\end{figure}

Figure~\ref{fig:gaas-wang} compares the scissor-corrected GaAs $\chi^{(2)}_{xyz}$ with the PBE-plus-scissors result of Wang et al. \cite{wang2017shg,wang2020erratum}.
Both calculations use a target gap of $1.42$ eV.
The shift is $0.896$ eV for our PBE bands and $0.86$ eV for their PBE bands.
We convert the longitudinal response along $[111]$ using $\chi^{(2)}_{eee}=(2/\sqrt{3})\chi^{(2)}_{xyz}$.

We compare the low-energy magnitudes at a fundamental photon energy of $0.40$ eV, below half the scissor-corrected direct gap ($0.71$ eV).
At this energy the projector calculation gives $196.8$ and $196.5$ pm/V in magnitude on the $48\times48\times48$ and $60\times60\times60$ $k$-point meshes, respectively.
Interpolating the curve in Fig.~4(a) of Ref.~\cite{wang2017shg} gives about $213$ pm/V at this energy.
The first prominent maximum is about $580$ pm/V at $1.60$ eV on our finer mesh and about $670$ pm/V at $1.5$--$1.6$ eV in the published curve.
Wang et al. use different pseudopotentials and a $250\times250\times250$ optical $k$-point mesh, so this comparison does not isolate the response method.

At a complex input energy of $0.40+0.05i$ eV on the $60\times60\times60$ mesh, the susceptibility obtained from the full second-order density-matrix current with analytic derivatives differs from the projector susceptibility by $0.010\%$ in complex norm.
Section~S3 of the Supplemental Material~\cite{supplemental} gives the corresponding susceptibilities on all three meshes in Table~S2.

The same GaAs Hamiltonian also tests THG for two independent cubic components, $\chi^{(3)}_{xxxx}$ and the input-symmetrized $\chi^{(3)}_{xxyy}$.
Figures~S1 and S2 of the Supplemental Material~\cite{supplemental} show the real and imaginary parts between $0$ and $2.0$~eV and the corresponding method and mesh differences, respectively.
On the half-shifted $48\times48\times48$ $k$-point mesh, the relative complex differences between the band sum and the projector over the 21 energies are $0.00044\%$ for $xxxx$ and $0.031\%$ for $xxyy$.
Over the five energies sampled on the half-shifted $96\times96\times96$ mesh, the corresponding complex spectral differences are $0.075\%$ and $0.114\%$.
Over the same energies, refining the projector calculation from the $48\times48\times48$ mesh changes the two components by $11.0\%$ and $2.0\%$, respectively, relative to the finer mesh.

A separate calculation with the field and polarization along $[111]$ compares both methods with the current from the full third-order density matrix.
At $0.40+0.05i$~eV on a $\Gamma$-centered $60\times60\times60$ mesh, the band-sum and projector susceptibilities differ by $0.011\%$ relative to the projector, and both differ by $28.6\%$ relative to the full susceptibility obtained from the current.

\subsection{Third-harmonic spectrum and sign change in silicon}
\label{subsec:si-thg-coherent}

We compare the projector method, the band sum, and the full third-order density-matrix current of Eq.~\eqref{eq:full-thg-current} for the same 14-orbital silicon model constructed from LDA eigenstates on a $20\times20\times20$ $k$-point mesh.
All three calculations use the same Hamiltonian and optical matrix elements, a $0.69$ eV scissor, and a fundamental energy broadening of $\hbar\eta=50$ meV from adiabatic switching.
The complex frequency $nz$ gives an energy broadening of $n\hbar\eta$ at the $n$th harmonic, as in Eq.~\eqref{eq:liouville}.

\begin{figure}[tb]
\centering
\includegraphics{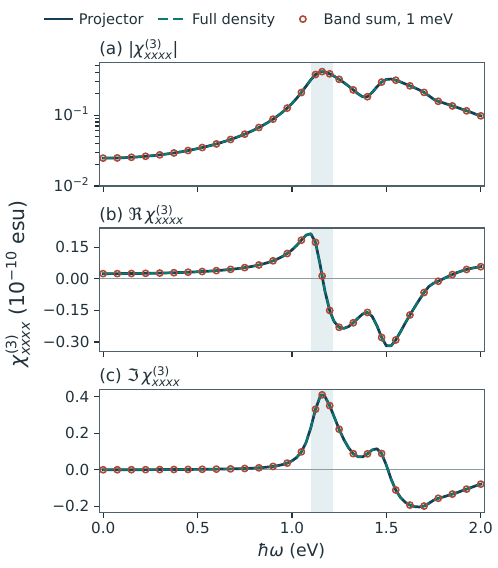}
\caption{\label{fig:si-thg-broad}Silicon THG on the half-shifted $96\times96\times96$ $k$-point mesh with the same Wannier Hamiltonian.
(a) Magnitude, (b) real part, and (c) imaginary part of $\chi^{(3)}_{xxxx}$ versus fundamental photon energy.
For the half-shifted mesh shown here, the projector and full density-matrix results differ by $0.45\%$ in complex norm at $2.00$ eV.
The magnitude axis is logarithmic.
Panels (b) and (c) use linear scales.
The open circles show every third evaluated frequency of the band sum at a $1$~meV cutoff.
The shaded region is the interval examined in Fig.~\ref{fig:si-thg-phase}.}
\end{figure}

Figure~\ref{fig:si-thg-broad} compares the magnitude and the real and imaginary parts of $\chi^{(3)}_{xxxx}$ from $0$ to $2$ eV on a half-shifted $96\times96\times96$ $k$-point mesh.
Each $k$ point is shifted by half the mesh spacing along each reciprocal-lattice direction.
Comparison with a $\Gamma$-centered mesh of the same size tests the dependence of the Brillouin-zone integral on the mesh offset.
The three methods use the same $25$ meV frequency spacing, with additional frequencies near the real-part zero.
The $0$ eV endpoint retains the $50$ meV broadening.
The band sum uses a $1$~meV energy cutoff, the middle of the three values compared near the sign change.

On the half-shifted $96\times96\times96$ mesh in Fig.~\ref{fig:si-thg-broad}, all three spectra reach their largest sampled magnitude at $1.16$~eV.
Over the 85 energies, the relative complex spectral differences from the full third-order density-matrix current are $0.0661\%$ for the projector and $0.0682\%$ for the band sum, with the norm of the full spectrum in the denominator.
The largest pointwise differences occur at $2.00$~eV and are $0.449\%$ and $0.448\%$, respectively.
At $2.00$~eV on the $\Gamma$-centered mesh of the same size, the projector and full density-matrix results have magnitudes that differ by $1.68\%$ and a relative phase of $11.3^\circ$, giving a $19.6\%$ difference in the complex susceptibility relative to the full density-matrix result.

Table~\ref{tab:si-thg-mesh} compares the projector and full density-matrix results at $2.00$ eV on four mesh sizes with the Hamiltonian and broadening held fixed.
On the $\Gamma$-centered $80\times80\times80$ mesh the magnitudes differ by $2.86\%$, but a phase difference of $25.2^\circ$ gives a relative complex difference of $43.1\%$.
The relative complex difference on the half-shifted mesh of the same size is $1.90\%$.
On the $192\times192\times192$ meshes the corresponding differences are $0.239\%$ for centered sampling and $0.0324\%$ for half-shifted sampling.
Changing the offset from centered to half-shifted changes the projector susceptibility by $16.8\%$ on the coarsest mesh and $0.188\%$ on the finest, compared with $27.5\%$ and $0.410\%$, respectively, for the full density matrix.
Table~S3 of the Supplemental Material~\cite{supplemental} gives the real and imaginary parts for all eight mesh and offset combinations.

\begin{table}[tb]
\caption{\label{tab:si-thg-mesh}Dependence of silicon $\chi^{(3)}_{xxxx}$ on the $k$-point mesh at a fundamental photon energy of $2.00$ eV and $\hbar\eta=50$ meV.
The first pair of columns gives the magnitude of the complex difference between the projector and full density-matrix susceptibilities as a percentage of the full susceptibility magnitude.
The second pair gives the change in each complex susceptibility between centered and half-shifted meshes, expressed as a percentage of the mean of its two magnitudes.}
\small
\setlength{\tabcolsep}{2pt}
\begin{ruledtabular}
\begin{tabular}{lrrrr}
 & \multicolumn{2}{c}{Same mesh (\%)} & \multicolumn{2}{c}{Change of offset (\%)}\\
\cmidrule(lr){2-3}\cmidrule(lr){4-5}
$k$-point mesh & Centered & Shifted & Projector & Full\\
\hline
$80\times80\times80$ & $43.1$ & $1.90$ & $16.8$ & $27.5$ \\%
$96\times96\times96$ & $19.6$ & $0.449$ & $6.45$ & $13.5$ \\%
$128\times128\times128$ & $4.51$ & $0.0714$ & $0.570$ & $4.10$ \\%
$192\times192\times192$ & $0.239$ & $0.0324$ & $0.188$ & $0.410$%
\end{tabular}
\end{ruledtabular}
\end{table}

For longitudinal THG, the difference between the polarization obtained from the full current and the reduced projector polarization can be written as the sum of two total derivatives with respect to $k_x$.
One arises from integration by parts in the projector reduction (Appendix~\ref{app:reduction}), and the other relates the current to the time derivative of the Berry-phase polarization.
Both derivatives integrate to zero over the periodic Brillouin zone.
On the centered $96\times96\times96$ mesh, their discrete sums give $(-0.01501-0.01229i)\times10^{-10}$ esu at $2.00$ eV, reproducing the difference between the full and projector susceptibilities to numerical roundoff (Sec.~S3.4 of the Supplemental Material~\cite{supplemental}).

At zero real photon energy and $50$~meV broadening, the band sum gives $0.024755$ on the centered mesh and $0.024757$ on the half-shifted mesh, in units of $10^{-10}$~esu.
The analytic full density-matrix current gives $0.024759$ on both meshes.

The magnitude alone conceals a change of sign near its maximum.
In the shaded interval of Fig.~\ref{fig:si-thg-broad}, $\operatorname{Re}\chi^{(3)}_{xxxx}$ passes through zero while the imaginary part remains finite.
To locate the crossing and test its sensitivity to the mesh offset and band-sum cutoff, we evaluate 11 frequencies from $1.10$ to $1.22$~eV and six additional frequencies near the zero on each $96\times96\times96$ mesh.

Table~\ref{tab:si-thg-coherent} gives the full complex response at $1.16$ eV.
The projector and full density-matrix results differ by less than $0.018\%$ in complex norm on the two $96\times96\times96$ meshes.
The three energy cutoffs probe the sensitivity of the band sum to the small splittings in the same Hamiltonian.

\begin{table}[tb]
\caption{\label{tab:si-thg-coherent}Silicon $\chi^{(3)}_{xxxx}$ at a complex fundamental energy of $1.16+0.05i$ eV on $\Gamma$-centered and half-shifted $96\times96\times96$ $k$-point meshes.
Values are in $10^{-10}$ esu in the peak-field convention.
The numbers in parentheses give the band-sum energy cutoff in meV.}
\setlength{\tabcolsep}{2pt}
\begin{ruledtabular}
\begin{tabular}{lcc}
Method & $\Gamma$-centered & Half-shifted\\
\hline
Projector & $+0.0135+0.4105i$ & $+0.0134+0.4104i$ \\%
Full density matrix & $+0.0134+0.4104i$ & $+0.0134+0.4104i$ \\%
Band sum (0.1) & $+0.0135+0.4105i$ & $+0.0134+0.4104i$ \\%
Band sum (1) & $+0.0137+0.4106i$ & $+0.0135+0.4105i$ \\%
Band sum (10) & $+0.0149+0.4103i$ & $+0.0140+0.4103i$%
\end{tabular}
\end{ruledtabular}
\end{table}

\begin{figure}[tb]
\centering
\includegraphics{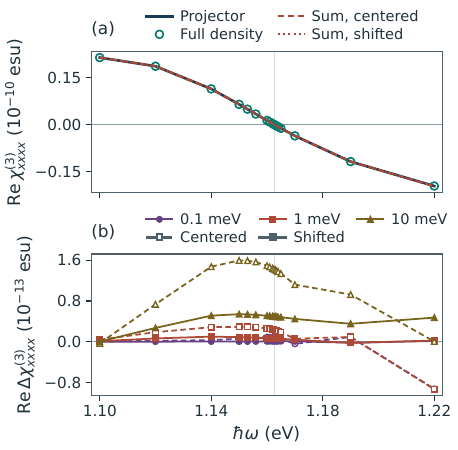}
\caption{Real part of the silicon THG susceptibility on $\Gamma$-centered and half-shifted $96\times96\times96$ $k$-point meshes at fixed Wannier inputs.
(a) Band sums at $1$~meV on both grids, with the projector and full density-matrix results on the shifted grid.
(b) Real part of the band sum minus the full density-matrix result on each grid, in units of $10^{-13}$~esu.
Dashed curves with open markers and solid curves with filled markers in (b) give centered and shifted sampling, respectively.
The shaded interval marks the projector and full density-matrix zero bracket on both meshes.}
\label{fig:si-thg-phase}
\end{figure}

Figure~\ref{fig:si-thg-phase} shows the real part of $\chi^{(3)}_{xxxx}$.
The projector and the full density-matrix current agree within $0.27\%$ in complex norm at every sampled frequency in the $1.10$--$1.22$ eV interval on both $96\times96\times96$ meshes.
A finer frequency search brackets their real-part zero within the same $0.50$ meV interval on both meshes, from $2.5$ to $3.0$ meV above the $1.16$ eV sample.
The imaginary part is about $0.4104$ in $10^{-10}$ esu there.
At a sample $4$ meV below $1.16$ eV, both calculations give a positive real part of about $0.0340$ in the same units.
At the same energy and a $1$~meV cutoff, the band sum gives $+0.03430$ on the centered mesh and $+0.03410$ on the half-shifted mesh.
For all three cutoffs and both offsets, it gives a positive real part at this sample and brackets the zero in the same $0.50$ meV interval as the full density matrix.

 \section{Conclusions}\label{sec:conclusions}

For a gapped independent-particle crystal driven by a monochromatic field, the polarization at $n\omega$ for $n\geq2$ can be calculated from the density-matrix response through order $n-1$ in the field.
Two properties of the occupied projector make this possible.
Its idempotency fixes the density response within each occupation subspace, and the trace in the Berry-phase polarization allows the final resolvent to act on a commutator involving only the equilibrium projector and its momentum derivative.
SHG therefore requires the first-order density, and THG the full second-order density.
Both can be evaluated using first and second covariant momentum derivatives of the Hamiltonian.
Higher harmonics generally require higher derivatives.

The hBN model tests the two formulas against published conductivity magnitudes at fixed band truncation.
The comparison recovers the positions and absolute scale of the SHG and THG resonances.
For GaAs, the projector and full second-order density-matrix calculations on the same Wannier Hamiltonian agree to $0.010\%$ in the complex longitudinal $[111]$ SHG susceptibility at $0.40$ eV when the current is evaluated with analytic derivatives.
For the $xxxx$ and $xxyy$ GaAs THG spectra, the differences between the band sum and the projector on the finer mesh are smaller than the changes in the corresponding projector spectra on mesh refinement.
In the separate longitudinal $[111]$ check at $0.40$~eV on a centered $60\times60\times60$ mesh, both THG methods differ from the full current by $28.6\%$.

In silicon, the projector, band sum, and full third-order density matrix place the zero of $\operatorname{Re}\chi^{(3)}_{xxxx}$ within the same $0.50$ meV interval near $1.16$~eV on both $\Gamma$-centered and half-shifted $96\times96\times96$ $k$-point meshes.
The imaginary part remains finite there.
Across the longitudinal spectrum of the 14-band model, the projector and band sum differ from the full current by less than $0.07\%$ in relative complex norm on the half-shifted mesh.
The projector obtains this agreement with the density response through second order and only occupied--unoccupied energy denominators.

The silicon response at $2.00$ eV illustrates the distinction between agreement on a common mesh and convergence of the Brillouin-zone integral.
On the half-shifted $96\times96\times96$ mesh the projector and full density-matrix susceptibilities agree within $0.45\%$, while changing to a centered mesh of the same size changes the projector susceptibility by $6.45\%$.
On $192\times192\times192$ meshes the offset dependence falls to $0.19\%$ for the projector and $0.41\%$ for the full density matrix.
Quantitative predictions for a material also depend on the convergence of the electronic basis and on interactions beyond the independent-particle approximation.
 \begin{acknowledgments}
The National Natural Science Foundation of China supported this work under Grant Nos.~T2600851, 22193044, 52403305, and 22361132544.
The Chinese Academy of Sciences also supported this work through its Key Research Program of Frontier Sciences, Project for Young Scientists in Basic Research (YSBR-024), and Strategic Priority Research Program (XDB0880000).
\end{acknowledgments}
 \section*{Data Availability}
The numerical data and scripts used to generate the figures and tables, including the archived Wannier matrices for the matched silicon response calculations, are available from the corresponding authors upon reasonable request.
 \appendix
\section{Polarization from the lower-order density-matrix response}
\label{app:reduction}

We suppress operator hats in this appendix and use $\langle A\rangle=\langle\operatorname{Tr} A\rangle_{\mathrm{BZ}}$.
The trace is taken at fixed crystal momentum before the Brillouin-zone average.

\subsection{Idempotency and expansion of the Berry phase}

For the real applied field, the defect $F=\rho^2-\rho$ satisfies $i\partial_tF=[H_{\mathrm{tot}},F]$.
Thus $F$ vanishes at all times when the initial state is a projector.
Collecting the products of $m$ positive-frequency amplitudes gives
\begin{align}
 P\rho_m+\rho_mP+C_m&=\rho_m .
\end{align}
Multiplication by $P$ on the left and right gives $P\rho_mP=-PC_mP$, and multiplication by $Q$ gives $Q\rho_mQ=QC_mQ$.
Since $[H,P]=0$, the Liouvillian preserves the two diagonal and two off-diagonal blocks separately.
Its action on the latter gives Eq.~\eqref{eq:arbitrary-recursion}.

For the field scaled by $h$, each positive-harmonic coefficient $\rho_m$ carries $(h\lambda)^m$, so collecting $h^{n-1}\lambda^n$ in Eq.~\eqref{eq:position-berry} gives
\begin{align}
 nK_n&=i\sum_{\substack{r+s+t=n\\r,t\geq0,\ s\geq1}}
 s\big\langle\rho_r[\rho_s,D_a\rho_t]\big\rangle .
 \label{eq:arbitrary-berry}
\end{align}
The factor $s$ comes from $\partial_h(h\lambda)^s=s h^{s-1}\lambda^s$ at fixed $\lambda$.
Of the three indices, only $s$ can equal $n$.
The term with $(r,s,t)=(0,n,0)$ contributes $-i\langle[P,D_aP]\rho_n\rangle$ to $K_n$.

\subsection{Transpose of the restricted resolvent}

Differentiating $P^2=P$ gives $P(D_aP)P=Q(D_aP)Q=0$.
Consequently, only $\mathcal O\rho_n$ contributes to $\langle[P,D_aP]\rho_n\rangle$.
For the bilinear pairing $\operatorname{Tr}(AB)$, cyclicity gives $\operatorname{Tr}(A[H,B])=-\operatorname{Tr}([H,A]B)$.
The map $\mathcal O$ is symmetric under this pairing and commutes with $\mathcal L$, so
\begin{align}
 \operatorname{Tr}(A\,\mathcal R(w)B)
 &=-\operatorname{Tr}\big[(\mathcal R(-w)A)B\big] .
 \label{eq:resolvent-transpose}
\end{align}
The transpose in this identity involves no complex conjugation.
Since $[H,P]=0$, $\mathcal R(w)$ also commutes with $[P,\cdot]$.
Substituting $\mathcal O\rho_n= i\mathcal R(nz)D_b\rho_{n-1}$ and using $Y_a(w)=i\mathcal R(w)D_aP$ now gives
\begin{align}
 \big\langle[P,D_aP]\rho_n\big\rangle
 &=-\big\langle[P,Y_a(-nz)]D_b\rho_{n-1}\big\rangle .
 \label{eq:output-transfer}
\end{align}
Finally, the connection commutators cancel in the derivative of a trace,
\begin{align}
 \partial_{k_b}\operatorname{Tr}(AB)
 &=\operatorname{Tr}\big[(D_bA)B+A(D_bB)\big] .
\end{align}
The integral of the left-hand side vanishes for a periodic trace, including when the Bloch bases on opposite zone faces are related by a unitary transformation.
Moving $D_b$ onto $[P,Y_a(-nz)]$ in Eq.~\eqref{eq:output-transfer} gives Eq.~\eqref{eq:arbitrary-reduced}.

For $n\geq3$, the only remaining derivative of $\rho_{n-1}$ in Eq.~\eqref{eq:arbitrary-reduced} has $(r,s,t)=(0,1,n-1)$.
The same integration by parts gives
\begin{align}
 \big\langle[P,\rho_1]D_a\rho_{n-1}\big\rangle
 &=-\big\langle(D_a[P,\rho_1])\rho_{n-1}\big\rangle .
\end{align}
Thus the largest differentiated density order is $n-2$.
For a longitudinal field, forming $\rho_m$ by Eq.~\eqref{eq:arbitrary-recursion} uses $D_b^jH$ through $j=m$.
The separate derivative $D_bY_b(-nz)$ requires $D_b^2H$.
Together these bounds give second derivatives for SHG and derivatives through order $n-1$ for $n\geq3$.

\subsection{Quadratic and cubic coefficients}

Set $n=2$ in Eq.~\eqref{eq:arbitrary-reduced} and use $\rho_0=P$ and $\rho_1=Y$.
The sum contains the triples $(1,1,0)$ and $(0,1,1)$, of which the first gives $\langle Y[Y,D_aP]\rangle=0$ by trace cyclicity.
The latter gives $\langle[P,Y]D_aY\rangle$ with weight $i/2$, so
\begin{align}
 K_2={}&-i\big\langle\big(D_b[P,Y_a(-2z)]\big)Y\big\rangle\notag\\
       &+\tfrac{i}{2}\big\langle[P,Y]D_aY\big\rangle .
 \label{eq:quadratic-reduced}
\end{align}
Integration by parts in $k_b$ changes the first term to $+i\langle[P,Y_a(-2z)]D_bY\rangle$.
Multiplication by $q^3=-1$ then gives Eq.~\eqref{eq:projector-shg}.

For $n=3$, set $\rho_2=X$ in Eq.~\eqref{eq:arbitrary-reduced} and cycle the traces in the sum as $\langle\rho_r[\rho_s,D_a\rho_t]\rangle=\langle[\rho_r,\rho_s]D_a\rho_t\rangle$.
The $(1,1,1)$ term vanishes, and the $(2,1,0)$ and $(1,2,0)$ terms combine to give $\langle[Y,X]D_aP\rangle$ with weight $i/3$.
The two terms with $r=0$ complete the sum, giving
\begin{align}
 K_3={}&-i\big\langle\big(D_b[P,Y_a(-3z)]\big)X\big\rangle\notag\\
 &+\tfrac{i}{3}\big(\langle[Y,X]D_aP\rangle+2\langle[P,X]D_aY\rangle\notag\\
 &\hspace{3.2em}+\langle[P,Y]D_aX\rangle\big).
\end{align}
Integrating the last trace by parts gives $-\langle[D_aP,Y]X\rangle-\langle[P,D_aY]X\rangle$.
The first of these cancels $\langle[Y,X]D_aP\rangle$, and cyclicity gives $\langle[P,X]D_aY\rangle=-\langle[P,D_aY]X\rangle$.
The three traces in parentheses therefore reduce to $-3\langle[P,D_aY]X\rangle$, leaving
\begin{align}
 K_3&=-i\big\langle\big(D_b[P,Y_a(-3z)]+[P,D_aY]\big)X\big\rangle .
 \label{eq:cubic-reduced}
\end{align}
With $q^4=1$, this is Eq.~\eqref{eq:projector-thg} and includes both diagonal blocks of $X$.
 \bibliography{references}
\end{document}